\documentclass[%
 reprint,
 amsmath,amssymb,
 aps,
]{revtex4-2}

\usepackage{graphicx}
\usepackage{float}
\usepackage{dcolumn}
\usepackage{bm}
\usepackage{gensymb}
\usepackage{siunitx}
\DeclareSIUnit[quantity-product = {}]{\percent}{\%}
\DeclareSIUnit{\clight}{\ensuremath{c}}
\usepackage{subcaption}
\usepackage{hyperref}
\hypersetup{
    colorlinks=true,
    linkcolor=blue,
    citecolor=blue,
    urlcolor=blue
}

\begin{document}

\title{Multiobjective Optimizations of a Rectilinear 6D Ionization Cooling Channel for a Muon Collider}

\author{Aubrey Zhang}
\email{aubreyz@uchicago.edu}
\affiliation{Department of Physics, University of Chicago, Chicago, IL 60637, USA}

\author{Young-Kee Kim}
\affiliation{Department of Physics, University of Chicago, Chicago, IL 60637, USA}

\author{Christopher M. Pierce}
\email{cmpierce@uchicago.edu}
\affiliation{Department of Physics, University of Chicago, Chicago, IL 60637, USA}

\date{December 10, 2026}

\begin{abstract}

Sufficiently high beam luminosity in a muon collider requires the 6D emittance of muon bunches produced at the target to be reduced by at least five orders of magnitude. Ionization cooling is a promising approach to address this problem. However, there exist inherent tradeoffs among competing performance objectives, which pose an important challenge in the design of an effective cooling system. This problem is well suited to multiobjective optimization. In this work, we use a genetic algorithm paired with full-physics simulations to investigate and optimize a previously proposed multistage rectilinear 6D ionization cooling channel. Using realistic ranges for the system parameters, we simultaneously optimize the final 6D emittance and total channel length across all cooling stages. We present a set of resulting solutions featuring those that reduce the total channel length by up to \qty{39.1}{\percent} while maintaining final emittances comparable to previously reported values, as well as those that achieve up to a \qty{23.6}{\percent} further reduction in final 6D emittance. We also optimize the final transverse and longitudinal emittances simultaneously, revealing a fundamental tradeoff well described by emittance exchange theory. Through theory-informed analyses and ablation studies on these optimized solutions, we show that the results in this work can provide guidance for future design choices and that they demonstrate the potential for more compact, efficient, and cost-effective ionization cooling channel designs for a future muon collider.
\end{abstract}

\maketitle

\section{Introduction}

A muon collider operating beyond the \qty{10}{\tera\electronvolt} energy scale would enable unprecedented high-precision studies of electroweak symmetry breaking while enabling significant discovery opportunities for WIMP dark matter, neutrino physics, and new physics beyond the Standard Model in general \cite{2026esppu_muon_collider_backup, accettura2023towards_muon_collider, muoncollider_us, han_electroweak_2021}. While the idea of colliding muon beams dates back several decades, efforts to realize a circular muon collider have gained renewed momentum in recent years \cite{Tikhonin1968, neuffer1979colliding_muon_beams, p5_2023_report}. Compared to more conventional hadron colliders and electron–positron colliders, a muon collider would offer at least two important advantages. Firstly, since muons are leptons, the full center-of-mass energy, $\sqrt{s}=2E_\mu$ for two equal-energy beams, would be available in point-like collisions \cite{palmer1997high_energy_colliders}. By contrast, the constituent partons of hadrons carry only a fraction of the hadron momenta, leading to collisions with an effective energy like $\sqrt{\hat{s}}\approx2E_{p}\sqrt{x_1x_2}$, where $x_1, x_2<1$ \cite{IMCCsummary2022, palmer1997high_energy_colliders}. Secondly, given that synchrotron radiation scales inversely with mass to the fourth power \cite{jackson1999classical}, muons would suffer significantly less energy loss during circular acceleration compared to their electron/positron counterparts that are 207 times lighter \cite{PDG:2024cfk}. Consequently, a circular muon collider promises to be substantially more energy efficient and compact compared to other proposed machines \cite{2026esppu_muon_collider_backup}.

Current proposals for a muon collider are targeting a final integrated luminosity of around \qty[per-mode = power]{10}{\per\atto\barn} \cite{accettura2023towards_muon_collider}. However, existing technologies in the target and beam bunching systems in the front end of the collider would produce an initial muon beam bunch with an unacceptably large emittance \cite{accettura2023towards_muon_collider, stratakis2015rectilinear_cooling}. Upon initial processing of the beam (described in more detail below), the normalized transverse and longitudinal emittances have been found in simulations to be \qty{17}{\milli\metre} and \qty{46}{\milli\metre} respectively, yielding a 6D emittance of \qty{13.29}{\cubic\centi\metre} \cite{stratakis2015rectilinear_cooling}. To achieve the desired luminosity, it is then necessary to reduce this 6D emittance by several orders of magnitude to reach sub-millimeter emittances while sufficiently suppressing particle loss.

Ionization cooling is one promising method that has the potential to overcome this challenge and meet system requirements \cite{stratakis2015rectilinear_cooling}. Cooling in the transverse 4D phase space is achieved by sending the beam through so-called absorbers: matter-filled volumes placed in the path of the beam that reduce the total momenta of the particles along their directions of motion through ionization energy loss \cite{stratakis2015rectilinear_cooling, neuffer1983principles_muon_cooling}. Using RF cavities, the momenta of the particles are then restored only in the longitudinal direction along the beamline \cite{stratakis2015rectilinear_cooling, neuffer1983principles_muon_cooling}. However, the momentum lost through the absorbers is only weakly dependent on particle energy \cite{neuffer1983principles_muon_cooling}. Thus, to effectively cool in the longitudinal plane, dispersion is added to the lattice by tilted solenoid magnets and wedge-shaped absorbers are used so that higher energy particles traverse through more absorber material and lose more energy than lower energy particles \cite{stratakis2015rectilinear_cooling, neuffer1983principles_muon_cooling}. This leads to a narrower longitudinal momentum distribution at the cost of some transverse heating, resulting in a transverse-longitudinal cooling tradeoff \cite{stratakis2015rectilinear_cooling}.

Since the conceptualization of the ionization muon cooling mechanism several decades ago, there have been several iterations of more realistic designs for an ionization cooling channel. Earlier designs proposed a ring-shaped cooling channel, which evolved into a helical Guggenheim-Museum-shaped system to address beam injection and extraction challenges \cite{Balbekov1998RingCooler, Palmer2005IonizationCooling, Snopok2009Guggenheim1, Snopok2009Guggenheim2}.
This so-called Guggenheim system was then simplified to become rectilinear and further improved into a tapered and staged design such that an effective cooling rate could be maintained throughout the channel \cite{Balbekov2013RFOFO, stratakis_tapered_2013, stratakis2015rectilinear_cooling, zhu2025rectilinear}. Since a similar time, work has also been done on a rectilinear ``helical FOFO snake" cooling channel that features periodically rotated solenoids and absorbers that could cool both antimuons and muons at the same time \cite{Alexahin2007ResonantDispersion, Alexahin2010HFOFO, Alexahin2018HFOFO, accettura2023towards_muon_collider}. Both the non-helical and helical snake rectilinear designs are actively in development. 

With these more recent rectilinear designs in mind, current proposals describe a full ionization cooling system consisting of three distinct sections, two 6D and one 4D \cite{stratakis2015rectilinear_cooling, accettura2023towards_muon_collider, 2026esppu_muon_collider_backup, palmer2007complete_ionization_cooling}. Before the first section, a single large bunch of muons with a large energy spread is captured from a pion production target in a channel known as the muon front end. Here, microbunches are formed in longitudinal phase space through phase rotation, such that the middle 21 bunches may be extracted to obtain a more manageable initial longitudinal emittance. These 21 bunches then enter the first section of ionization cooling, where they are cooled just to the extent that they can be merged back into a single bunch \cite{rogers2013muon_front_end, 2026esppu_muon_collider_backup, stratakis2015rectilinear_cooling}. Previous work has shown that bunch merging causes 6D emittance to grow significantly \cite{bao2016bunch_merging}. Thus, the beam must undergo a second section of ionization cooling that is both longer and more aggressive near the end; the bulk of the cooling will likely occur here. Before entering the acceleration system, the beam undergoes a final section of 4D cooling, where the transverse emittance can be further reduced while the longitudinal emittance is allowed to increase \cite{2026esppu_muon_collider_backup, fu2024final_cooling_thick_wedges, sayed2015high_field_low_energy}.

Previous work on (non-helical) rectilinear designs of a 6D ionization cooling channel has already been able to achieve desirable final transverse and longitudinal emittances in simulations \cite{stratakis2015rectilinear_cooling, zhu2025rectilinear, 2026esppu_muon_collider_backup}. For example, the system in Ref.~\cite{stratakis2015rectilinear_cooling} achieved a transverse emittance of \qty{0.28}{\milli\metre} and a longitudinal emittance of \qty{1.57}{\milli\metre}, with a total beam transmission of around \qty{20.8}{\percent} across the two cooling sections together (\qty{51.9}{\percent} in the first section and \qty{39.9}{\percent} in the second section) excluding losses from bunch merging. A more recent work that proposes improvements to this system, featuring generally more ambitious magnetic field requirements, has also been able to achieve an even lower transverse emittance of \qty{0.14}{\milli\metre} and a longitudinal emittance of \qty{1.56}{\milli\metre}, though with a total transmission of \qty{14.2}{\percent} \cite{zhu2025rectilinear}.

These results demonstrate the potential of rectilinear cooling channels and motivate a more systematic exploration of their performance limits. However, given that several parameters can be independently tuned in every stage of the cooling system, the resulting high-dimensional parameter space is difficult to explore comprehensively by hand. It is plausible that certain combinations of parameters, whose effects interact across the entire cooling system, could further improve the system's overall performance and efficiency. Furthermore, for pairs of important but competing metrics, such as the transverse and longitudinal cooling performance, it would be insightful and practical to obtain full sets of solutions that improve both metrics while also revealing the nature of the tradeoffs between them. 

The optimization of multiple equally important but conflicting objectives yields a set of optimal solutions, known as a Pareto front. Within a solution space, a Pareto front consists of all solutions that satisfy a specified set of constraints (feasible solutions) and for which one objective cannot be improved without worsening another \cite{diesel_engine_pareto_front}. These solutions are said to dominate all other feasible solutions, where one solution dominates another if it is at least as good in every objective and superior in at least one objective \cite{diesel_engine_pareto_front}. Quantitatively, for a set of N objectives $f_i$ that need to be minimized, one feasible solution $x_r$ dominates another $x_q$ if and only if 
\begin{equation}
\begin{aligned}
    &\forall i \in \{1,2,\ldots,N\},\ f_i(x_r) \leq f_i(x_q) \\
    &\text{and}\  \exists j \in \{1,2,\ldots,N\}
    \text{ such that } f_j(x_r) < f_j(x_q).
\end{aligned}
\end{equation}
Thus, for two conflicting objectives, the Pareto front can be interpreted intuitively as the best achievable tradeoff curve. 

One way to iteratively search for the Pareto front of a multiobjective optimization problem is by using a genetic algorithm, which takes inspiration from natural selection and has historically been a powerful tool in assisting accelerator design \cite{hajima1992optimization, bazarov2005multivariate, hofler2013innovative, Pierce2020photoinjector}. In such an algorithm, an initial population of individuals is generated, with each individual characterized by a genotype, consisting of a set of tunable parameters, and a phenotype, consisting of the resulting objective values. The fittest (nondominated) individuals are then selected to reproduce, yielding a new generation with potentially superior phenotypes. After many generations of selection and reproduction, the population then converges towards an approximation of the Pareto front \cite{deb2002nsga2, diesel_engine_pareto_front, petrowski_evolutionary_2016, auger_hypervolume-based_2012}.

In this work, we use a multiobjective genetic algorithm paired with full-physics simulations to examine the performance tradeoffs and possible improvements in longitudinal and transverse emittance, 6D emittance, beam transmission, and total system length of the second section of the rectilinear 6D cooling channel design in Ref.~\cite{stratakis2015rectilinear_cooling}. This article begins in Sec.~\ref{sec:design_and_baseline} with a description of the components of the second section of the cooling system and its tunable parameters, followed by a description of the genetic algorithm and the properties of the initial beam bunch used for all optimizations. In Sec.~\ref{sec:emit_vs_len}, we then present results of an optimization of final 6D emittance and total system length, with a minimum beam transmission set as a constraint. The optimization yields an approximate Pareto front that demonstrates the tradeoff between these two objectives and contains solutions that use significantly shorter systems to achieve equal or lower final emittances compared to the baseline in Ref.~\cite{stratakis2015rectilinear_cooling}. We also present in Sec.~\ref{sec:trans_vs_long} results of an optimization of transverse and longitudinal emittances, in which we find improvements in the achievable emittances and an approximate Pareto front with solutions that are consistent with emittance exchange theory. Finally, to better understand how these improvements are achieved, we present in Sec.~\ref{sec:analyses_of_select_solutions} ablation studies on groups of tunable system parameters of two solutions located at distinctly different places on the Pareto front of the 6D emittance and length optimization. We conclude by discussing some possible interpretations of these studies and provide considerations for future improved designs of a muon cooling channel for a muon collider.

\begin{figure}[t]
\includegraphics{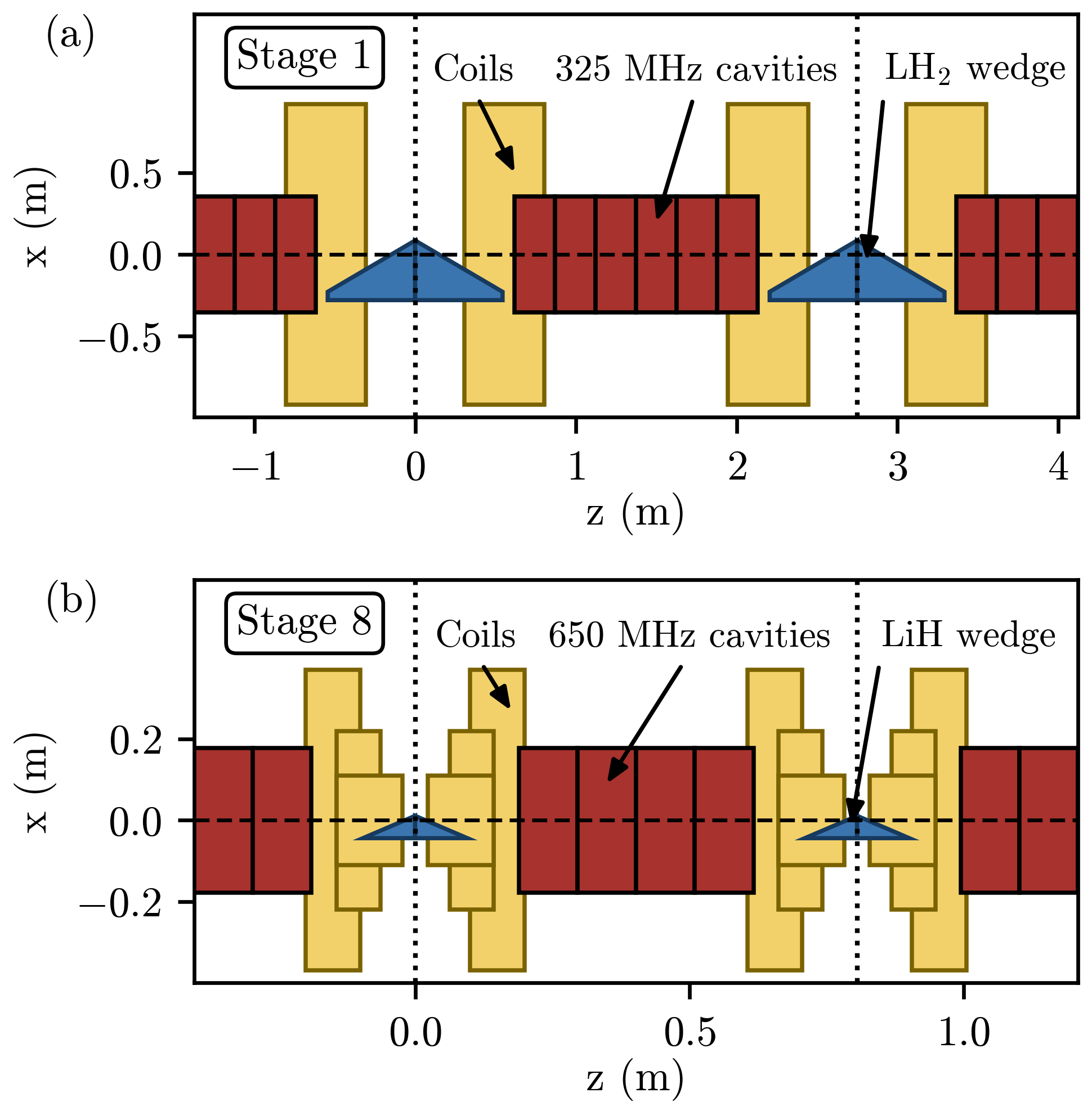}
\caption{Cross-sectional view of a segment of Stage 1 (a) and Stage 8 (b) of the second section of the cooling system in Ref.~\cite{stratakis2015rectilinear_cooling}. In the later stages, additional solenoids (yellow) are nested within one another to create the stronger necessary magnetic fields. The vertical dotted lines mark the boundaries of a single cooling cell.}
\label{fig:cooling_cells}
\end{figure}

\section{Cooling Channel Design and Baseline Performance}
\label{sec:design_and_baseline}

The second section of the cooling system proposed in Ref.~\cite{stratakis2015rectilinear_cooling} is divided into eight stages, each of which is further divided into a series of identical cells arranged in a rectilinear fashion. As shown in Fig.~\ref{fig:cooling_cells}, each stage consists of a series of three main components: solenoid magnets (yellow), wedge-shaped absorbers (blue) filled with liquid hydrogen in the earlier stages and lithium hydride in the later stages, and RF accelerating cavities (red) \cite{stratakis2015rectilinear_cooling}. Moving down the stages, the cooling channel uses shorter cells and stronger magnetic fields, increasing from \qty{2.6}{\tesla} to \qty{13.6}{\tesla} for the peak on-axis field (or even higher in newer iterations of the design), in order to maintain a significant cooling rate \cite{stratakis2015rectilinear_cooling, zhu2025rectilinear}. These stronger fields in the later stages are achieved through a combination of higher currents in the solenoid magnets and nested arrangements of the solenoids, as shown in Fig.~\ref{fig:cooling_cells}(b).

Progressively stronger focusing fields are needed because each cooling stage has a minimum achievable (equilibrium) 6D emittance proportional to the lattice beta function at which the heating and cooling rates of the beam are equal \cite{neuffer1983principles_muon_cooling, stratakis2015rectilinear_cooling, stratakis_tapered_2013}. As the beam approaches an equilibrium emittance, cooling becomes less efficient with each additional cell. Thus, to sustain an effective cooling rate throughout the system, successive stages use stronger solenoid fields to lower the equilibrium emittance, keeping the beam sufficiently far from equilibrium until the final stages \cite{stratakis2015rectilinear_cooling, stratakis_tapered_2013}.

This system was originally simulated in Ref.~\cite{stratakis2015rectilinear_cooling} using the 3D particle tracking code ICOOL \cite{ICOOL1999}. For this study, the cooling lattice is translated to the Geant4-based particle tracking program G4beamline \cite{g4beamline2011}. Our simulations of the system use an initially Gaussian muon bunch, with first and second moments of the 6D distribution that match those used in Ref.~\cite{stratakis2015rectilinear_cooling}. This distribution has an average momentum of \qty{206}{\mega\electronvolt\per\clight} and transverse and longitudinal emittances of \qty{5.1}{\milli\metre} and \qty{8.7}{\milli\metre} (calculated using \qty{99.9}{\percent} and \qty{98}{\percent} of the beam respectively). We find general consistency between the two codes, which is expected from previous work and validates our method of resampling the initial beam \cite{yoshikawa2010comparison}. The signed percent differences (G4beamline minus ICOOL) in final transverse emittance, longitudinal emittance, and transmission are \qty{+3.8}{\percent}, \qty{+20.8}{\percent}, and \qty{-4.5}{\percent}, respectively.

\section{Optimization of Total 6D Emittance and Total System Length}
\label{sec:emit_vs_len}

A major goal of a cooling system is to reduce the 6D emittance of the beam as much as possible while maintaining a high beam transmission, thereby maximizing the final beam luminosity. However, while working towards optimizing the luminosity, practical designs must also seriously consider the total resources needed to create a well-performing system to minimize costs. For a rectilinear muon cooling channel, one metric that directly influences the total cost of the system is its total length. Thus, we perform optimizations that simultaneously minimize the final total 6D emittance and the total length of the cooling channel, allowing us to explore potential system improvements as well as the tradeoffs between these two competing objectives.

Aside from the number of cells, which determines the system length, the following parameters are tunable in each stage during the optimization: the absorber angle and offset, RF cavity phase and amplitude, and solenoid current and tilt. Furthermore, we set a lower-bound constraint of \qty{32.74}{\percent} on the total beam transmission to ensure that all solutions found by the optimizer are above the baseline obtained from our G4beamline simulation of the second cooling section in Ref.~\cite{stratakis2015rectilinear_cooling}. This minimum transmission is lower than the value originally reported in Ref.~\cite{stratakis2015rectilinear_cooling} because we use a slightly revised version of the baseline cooling channel design files provided by the authors. A complete description of the decision variables, objectives, and constraints for this optimization problem can be found in Table~\ref{tab:optimization_settings}.

To perform the optimization, we used the Non-dominated Sorting Genetic Algorithm II (NSGA-II) with a simulated binary crossover probability of \qty{50}{\percent}, a polynomial mutation probability of $1/n$, where $n$ is the number of decision variables (tunable parameters in the system), and distribution indices $\eta_c=\eta_m=20$ \cite{deb2002nsga2, deb1995simulated_binary_crossover, deb2001multiobjective}. The population size was set to 48. For the first 400 generations of the optimization, the simulations were carried out using 10k initial particles. This was followed by an additional 25 generations using 100k initial particles to obtain more accurate and precise final emittances.

\begin{figure*}[t]
\centering
\includegraphics{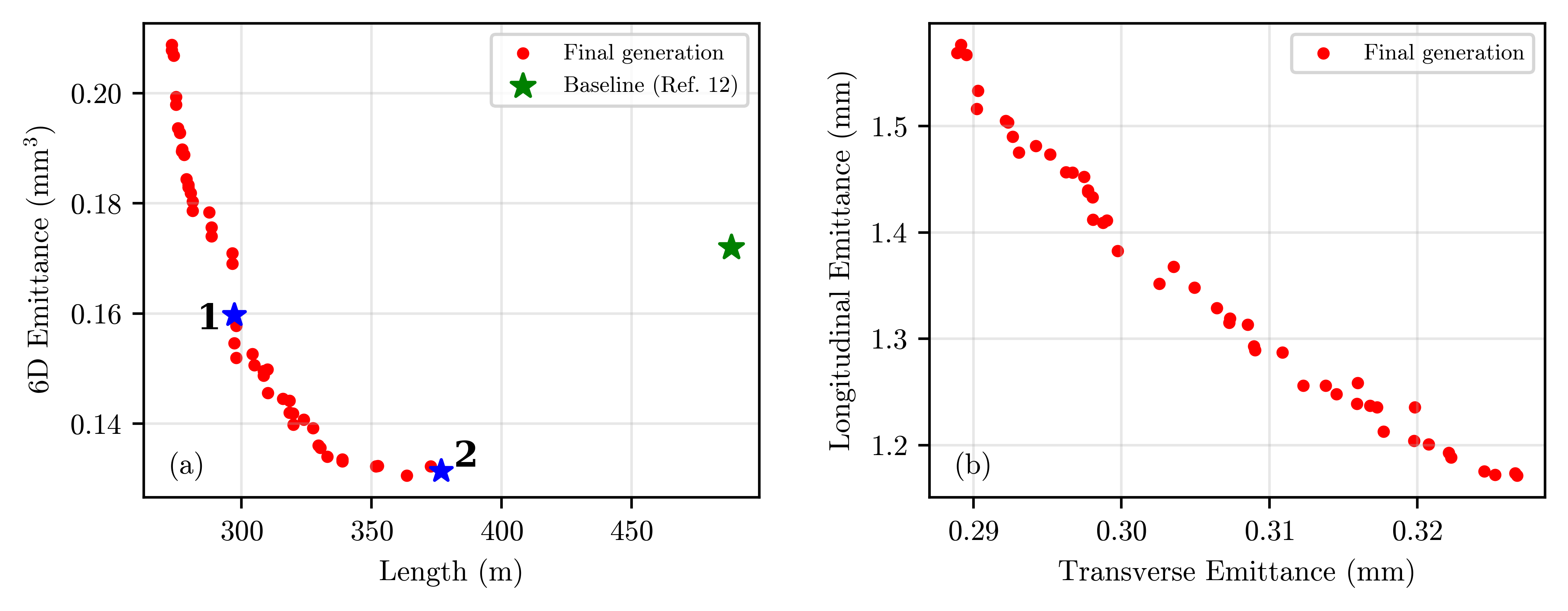}
\caption{\label{fig:pareto_fronts_final_gens_100k}(a) Pareto front formed by the individuals in the final 425th generation of the optimization of final 6D emittance and total system length, along with the baseline point obtained using the parameters in Ref.~\cite{stratakis2015rectilinear_cooling}. Representative solutions 1 and 2 discussed in the main text are highlighted by the blue points. (b) Pareto front formed by the individuals in the final 231st generation of the optimization of final transverse emittance and longitudinal emittance.} 
\end{figure*}

Fig.~\ref{fig:pareto_fronts_final_gens_100k}(a) shows the approximate Pareto front in the final generation, which contains solutions that achieve up to a \qty{39.1}{\percent} shorter total system length while still yielding 6D emittances comparable to the baseline, as well as solutions that achieve up to a \qty{23.6}{\percent} lower 6D emittance than the baseline while still shortening the length by at least \qty{22.8}{\percent}. All these solutions achieve beam transmissions relatively close to the minimum value, with at most a \qty{4.7}{\percent} improvement.

In Secs.~\ref{sec:solution_1} and \ref{sec:solution_2}, we examine two useful representative solutions from the Pareto front: one that shortens the system the most while achieving approximately the same 6D emittance as the baseline and one that lowers the 6D emittance as much as possible at the cost of using a slightly longer system compared to the other solutions.

\begin{table*}[t]
\caption{\label{tab:optimization_settings} Decision variable ranges, objectives, and constraint used in the optimization of 6D emittance and length.}
\begin{ruledtabular}
\scriptsize
\renewcommand{\arraystretch}{1.3}
\begin{tabular*}{\textwidth}{@{\extracolsep{\fill}}lcccccccc}
& \multicolumn{8}{c}{Range} \\ [-0.6em]
\multicolumn{1}{c}{} &
\multicolumn{8}{c}{\rule{0.74\textwidth}{0.4pt}} \\
Decision variable & Stage 1 & Stage 2 & Stage 3 & Stage 4 & Stage 5 & Stage 6 & Stage 7 & Stage 8 \\
\hline
Half of absorber angle (\unit{\degree}) & 55--70 & 48.5--68.5 & 46.5--66.5 & 52--72 & 20.5--40.5 & 35--55 & 35--55 & 50--70 \\
Absorber offset (\unit{\milli\metre}) & 68.8--103.2 & 66.4--99.6 & 60--90 & 46.4--69.6 & 24.8--37.2 & 18.4--27.6 & 16--24 & 3--13.2 \\
Solenoid tilt (\unit{\degree}) & 0.8--1.2 & 1.0--1.5 & 0.9--1.3 & 0.9--1.3 & 0.46--0.86 & 0.5--0.9 & 0.6--1 & 0.4--0.8 \\
Solenoid current density (\unit{\ampere\per\square\milli\metre}) & 69.10--70.50 & 89.10--90.90 & 121.77--124.23 & 93.06--94.94 & 166.42--169.78 & 183.15--186.85 & 196.02--199.98 & 217.80--222.20 \\
RF cavity phase (\unit{\degree}) & 27--47 & 35--47 & 24--54 & 34--64 & 34--64 & 34--64 & 31--61 & 32--62 \\
RF cavity max gradient (\unit{\mega\volt\per\metre}) & 16--19.19 & 15--19.70 & 16--21.21 & 17--22.73 & 22--27.27 & 23--28.79 & 21--26.26 & 23--28.28 \\
Number of cells & 8--21 & 15--33 & 25--55 & 23--51 & 43--92 & 36--78 & 43--51 & 28--62 \\
\hline\hline
Objective & \multicolumn{8}{c}{Goal} \\ 
\hline
6D emittance (\unit{\cubic\milli\metre}) & \multicolumn{8}{c}{Minimize} \\ 
Total length (\unit{\metre}) & \multicolumn{8}{c}{Minimize} \\ 
\hline\hline
Constraint & \multicolumn{8}{c}{Value} \\
\hline
Transmission & \multicolumn{8}{c}{$> \qty{32.74}{\percent}$} \\
\end{tabular*}
\end{ruledtabular}
\end{table*}

\begin{table*}[t]
\caption{\label{tab:baseline_params} Baseline Parameters.}
\begin{ruledtabular}
\scriptsize
\renewcommand{\arraystretch}{1.3}
\begin{tabular}{lcccccccc}
& \multicolumn{8}{c}{Value} \\
\cline{2-9}
Decision variable & Stage 1 & Stage 2 & Stage 3 & Stage 4 & Stage 5 & Stage 6 & Stage 7 & Stage 8 \\
\hline
Half of absorber angle (\unit{\degree}) & 60 & 58.5 & 56.5 & 62.0 & 30.5 & 45 & 45 & 60 \\
Absorber offset (\unit{\milli\metre}) & 86.0 & 83.0 & 75.0 & 58.0 & 31.0 & 23.0 & 20.0 & 11.0 \\
Solenoid tilt (\unit{\degree}) & 0.9 & 1.3 & 1.1 & 1.1 & 0.66 & 0.7 & 0.8 & 0.60 \\
Solenoid current density (\unit{\ampere\per\square\milli\metre}) & 69.8 & 90 & 123.00 & 94.00 & 168.10 & 185.00 & 198.00 & 220 \\
RF cavity phase (\unit{\degree}) & 41 & 41 & 39 & 49.0 & 49.0 & 49.0 & 46.0 & 47.0 \\
RF cavity max gradient (\unit{\mega\volt\per\metre}) & 19 & 19.5 & 21 & 22.5 & 27.0 & 28.5 & 26.0 & 28.0 \\
Number of cells & 20 & 32 & 54 & 50 & 91 & 77 & 50 & 61 \\

\end{tabular}
\end{ruledtabular}
\end{table*}

\section{Optimization of Transverse and Longitudinal Emittance}
\label{sec:trans_vs_long}

One pair of objectives that has a tradeoff relationship well understood through theory is the transverse and longitudinal cooling rates. This motivates us to explore whether a genetic algorithm-based optimization minimizing final transverse emittance and final longitudinal emittance is able to discover a Pareto front that is consistent with the expected coupling between these two metrics. Beyond a comparison between simulation and theory, such an optimization would also allow us to explore the flexibility of the system to prioritize cooling in one plane over the other.

For this optimization, we used the same decision variables, variable ranges, and constraints as those in Table~\ref{tab:optimization_settings}, with individuals from the 6D emittance and length optimization serving as an initial seed population. After 212 generations using 10k initial particles followed by 19 generations using 100k particles, we obtained a distinctly shaped Pareto front, as shown in Fig.~\ref{fig:pareto_fronts_final_gens_100k}(b). The individuals of this final population have an average 6D emittance of \qty{0.126}{\cubic\milli\metre} and a standard deviation in 6D emittance of \qty{0.0024}{\cubic\milli\metre}.

We may attempt to explain the source of this tradeoff in the final population using the theory of emittance exchange, which describes how adding dispersion to the beam to cool longitudinally comes at the cost of increasing the transverse emittance. Specifically, the change in the transverse normalized RMS emittance passing through a rectilinear cooling channel is described by 
\begin{equation}\label{eq:trans_cool}
    \dfrac{d\epsilon_T}{ds} = -\dfrac{g_T}{\beta^2E} \dfrac{dE}{ds}\epsilon_T + C_1(E),
\end{equation}
while the longitudinal emittance changes according to 
\begin{eqnarray}\label{eq:long_cool}
    \dfrac{d\epsilon_L}{ds} = -\dfrac{g_L}{\beta^2E} \dfrac{dE}{ds}\epsilon_L + C_2(E),
\end{eqnarray}
where $E$ is the beam energy, $dE/ds$ is the magnitude of the rate of energy loss through the absorber material, $C_1(E) \propto1/E$ describes transverse heating due to multiple scattering, $C_2(E)$ describes longitudinal heating due to energy straggling, which increases rapidly with energy, and $g_T$ and $g_L$ are the transverse and longitudinal cooling partition numbers \cite{neuffer1983principles_muon_cooling, neuffer2004intro_muon_cooling}. Importantly, $g_T=1-D/2w$ (averaging $g$ in the $x$ and $y$ planes) and $g_L=g_{L,1}+D/w$, where $D$ is the Courant-Snyder dispersion function at the absorber, $w$ is the distance from the beam to the tip of a triangular wedge absorber (equivalently, the vertical offset of the absorbers in Fig.~\ref{fig:cooling_cells}), and $g_{L, 1}(E)=\frac{\beta^2 E}{dE/ds}\frac{\partial}{\partial E}\left( \frac{dE}{ds}\right)$, which for sufficiently large muon energies (ones used in the cooling process) is positive but small \cite{neuffer2004intro_muon_cooling, courant1958alternating_gradient}. Consequently, $g_T$ and $g_L$ are coupled, with the dispersion factor $D/w$ contributing dominantly to longitudinal cooling at the expense of transverse cooling.

With these cooling equations in mind, we would expect the solenoid tilts and/or the absorber offsets to vary the most across the individuals in the final population (assuming that the other tunable parameters also generally affect transverse and longitudinal cooling performance similarly and independently from the tilts and offsets). Indeed, selecting two solutions on opposite ends of the Pareto front, we find that the greatest percent difference by far between the parameters of the two solutions is in the absorber offset in Stage 8 at approximately \qty{41}{\percent}, while all the other parameters excluding the numbers of cells are different by less than \qty{11}{\percent}, with most less than \qty{1}{\percent}. The final total channel length in meters is also only different by approximately \qty{3}{\percent} between the two solutions.

However, we note that this analysis does not imply that exchanging the cooling in the longitudinal and transverse planes through the dispersion preserves the total 6D cooling rate in general. Indeed, we will see in Sec.~\ref{sec:equilibrium_emittance} that cooling preferentially in the longitudinal plane should allow greater net cooling in 6D phase space.

\section{Analyses of Select Solutions}
\label{sec:analyses_of_select_solutions}

In this section, we examine in greater detail the performance of two representative solutions selected from the final generation of the 6D emittance and length optimization discussed in Sec.~\ref{sec:emit_vs_len}. All results presented here are found through simulations using an initial particle count of 100k. 

\subsection{Solution 1 - Shortest Length}
\label{sec:solution_1}

\begin{figure*}[t]
\centering
\includegraphics{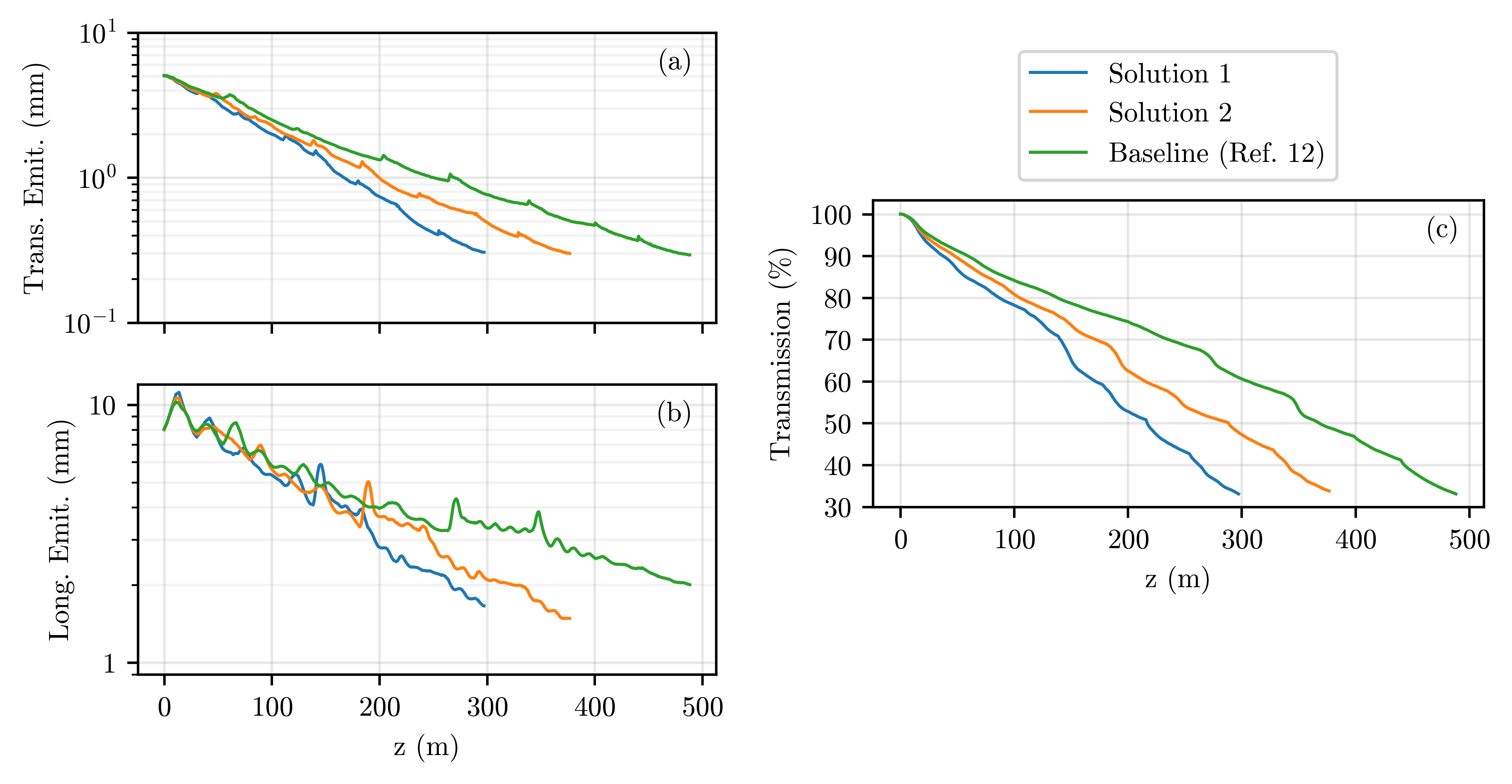}
\caption{Semi-log plot of the evolution of the transverse (a) and longitudinal (b) emittances through the length of each stage of the cooling system using selected sets of parameters found by the optimizer (the same two solutions labeled in Fig.~\ref{fig:pareto_fronts_final_gens_100k}(a)) and using the baseline parameters in Ref.~\cite{stratakis2015rectilinear_cooling}. (c) Evolution of the percentage of the beam transmitted through the optimized systems and through the baseline system.}
\label{fig:emit_and_trans_unpartitioned}
\end{figure*}

\begin{figure*}[t]
\centering
\includegraphics{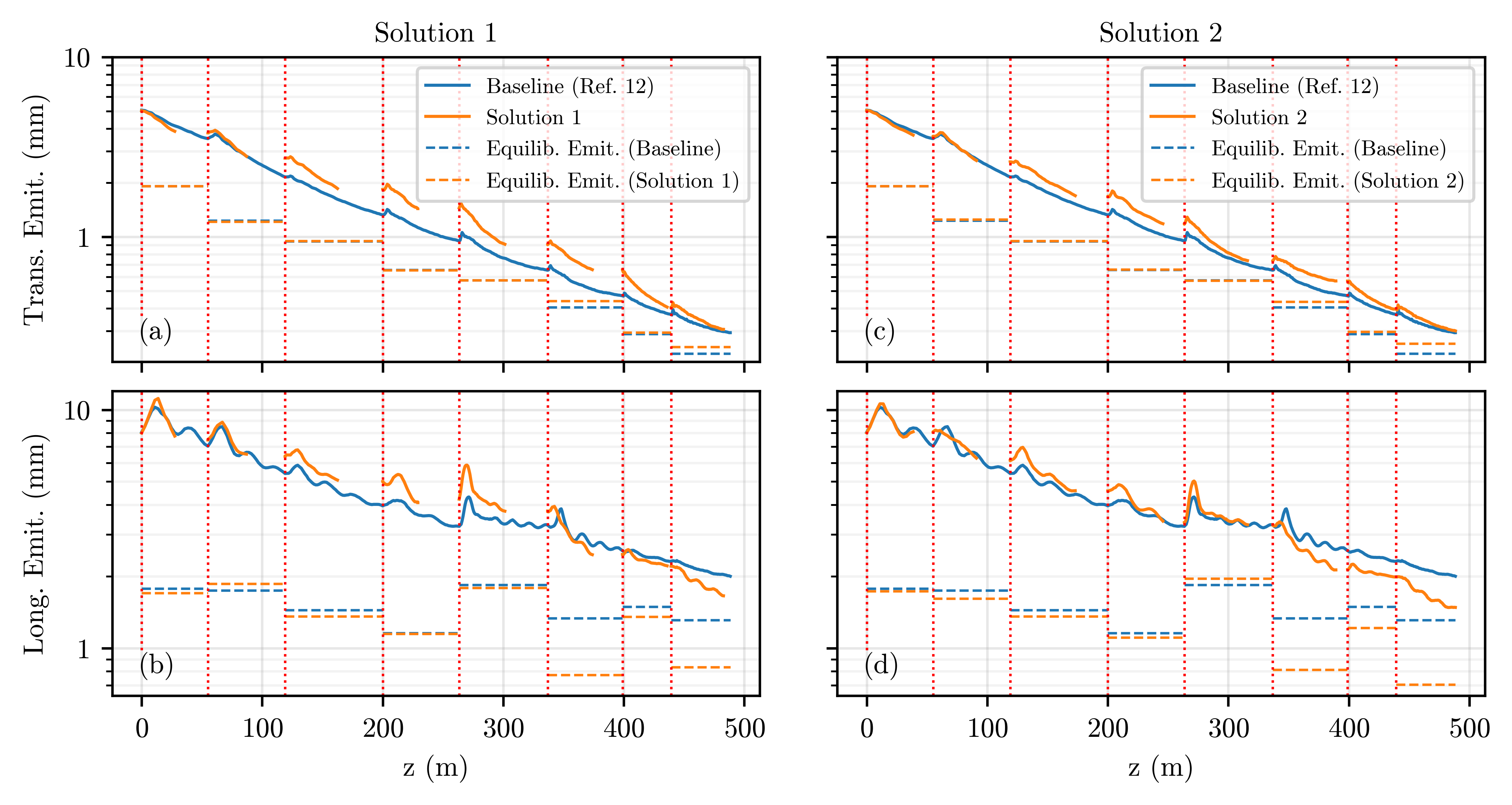}
\caption{\label{fig:combined_emit_partitioned} A stage-aligned visualization of the evolution of the transverse and longitudinal emittances through each cooling stage of the baseline system and of Solution 1 and Solution 2 from the optimization of 6D emittance and system length. The dotted red vertical lines mark the beginning of each stage in the baseline system. Emittances for the two optimized solutions are plotted with the beginning of each stage aligned with that of the baseline system. The horizontal dotted lines mark the equilibrium emittances of each stage, as discussed in Sec.~\ref{sec:equilibrium_emittance}.}
\end{figure*}

As labeled by the number ``1" in Fig.~\ref{fig:pareto_fronts_final_gens_100k}(a), Solution 1 is one solution found by the optimizer that can achieve a \qty{39.1}{\percent} shorter total system length, reducing the baseline \qty{488.4}{\metre} to \qty{297.2}{\metre}, while still achieving a 6D emittance \qty{7.1}{\percent} less than the baseline value, \qty{0.172}{\cubic\milli\metre}. Specifically, the final transverse and longitudinal emittances achieved by this solution are \qty{0.31}{\milli\metre} and \qty{1.68}{\milli\metre} respectively, while the baseline values are \qty{0.29}{\milli\metre} and \qty{2.01}{\milli\metre} respectively. Table~\ref{tab:example1_params} lists all the parameters of Solution 1, and Figs.~\ref{fig:emit_and_trans_unpartitioned}, \ref{fig:combined_emit_partitioned}(a), and \ref{fig:combined_emit_partitioned}(b) show the evolution of the emittances and beam transmission through the system for Solution 1 and the baseline. 

\begin{figure*}[t]
\centering
\includegraphics{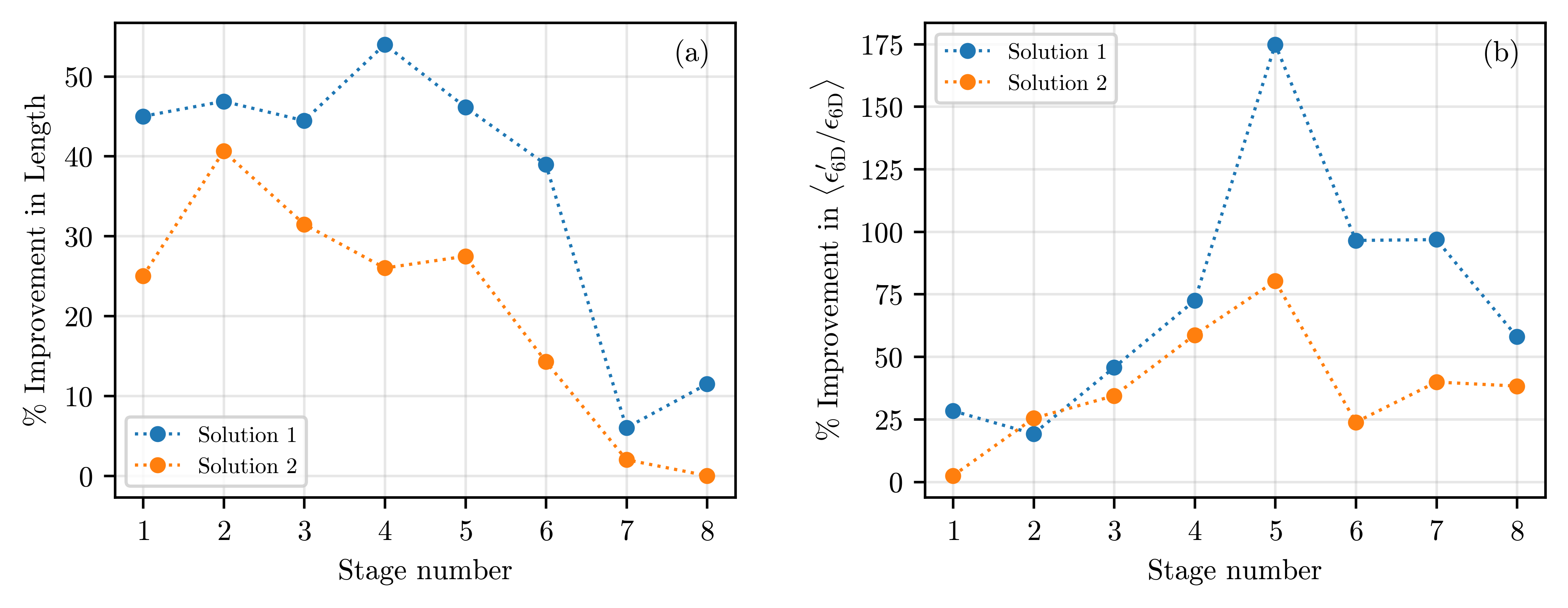}

\caption{Percent improvements in the system length in meters (a) and average relative 6D cooling rate (b) for each stage of Solutions 1 and 2 relative to the baseline.}
\label{fig:percent_changes}
\end{figure*}

The individual cell lengths for each stage from Stage 1 to Stage 8 are \qty{2.75}{\metre}, \qty{2.00}{\metre}, \qty{1.50}{\metre}, \qty{1.27}{\metre}, and \qty{0.81}{\metre} for the last four stages. Using these values to convert the number of cells in each stage to lengths in meters, we find that Stages 1 to 6 have reductions in length ranging from \qty{24.2}{\metre} (Stage 6) to \qty{36.0}{\metre} (Stage 3), while Stages 7 and 8 are only shortened by \qty{2.4}{\metre} and \qty{5.6}{\metre} respectively. The percent improvement in physical length for each stage is shown in Fig.~\ref{fig:percent_changes}(a).

Compared to the baseline parameters listed in Table~\ref{tab:baseline_params}, we find that aside from the number of cells in each stage, the three parameters most different from the baseline are the solenoid tilt in Stage 6, which is greater by \qty{24.3}{\percent}, the absorber offset in Stage 8, which is smaller by \qty{15.7}{\percent}, and the RF cavity phase in Stage 6, which is greater by \qty{8.7}{\percent}. The solenoid tilt and absorber offset are also the parameters with the greatest changes on average across the stages.

\subsection{Solution 2 - Lowest Emittance}
\label{sec:solution_2}

As labeled by the number ``2" in Fig.~\ref{fig:pareto_fronts_final_gens_100k}(a), Solution 2 achieves a \qty{23.6}{\percent} lower 6D emittance than the baseline at the cost of a longer total length of \qty{376.8}{\metre} compared to Solution 1. This solution represents those found by the optimizer that compromise system length the most in order to lower the final 6D emittance. Nevertheless, these solutions are still considerably shorter systems than the baseline. Table~\ref{tab:example2_params} lists all the parameters used for Solution 2. 

The final transverse and longitudinal emittances achieved by this solution are \qty{0.30}{\milli\metre} and \qty{1.48}{\milli\metre} respectively, which yields a 6D emittance of \qty{0.131}{\cubic\milli\metre}. Thus, as shown in Figs.~\ref{fig:emit_and_trans_unpartitioned}(b) and \ref{fig:combined_emit_partitioned}(d), the improvement in 6D emittance is due to a reduction in the longitudinal emittance; the 4D transverse emittance increases by \qty{3.2}{\percent} while the longitudinal emittance decreases by \qty{26.0}{\percent}. This preference of the optimizer for a lower longitudinal emittance is also present in Solution 1, where a 6D emittance closer to the baseline is achieved with a lower longitudinal emittance and a higher transverse emittance. 

Compared to the baseline parameters, we observe that aside from the number of cells in each stage, the two parameters most different from the baseline are again the solenoid tilt in Stage 6, which is greater by \qty{22.9}{\percent}, and the absorber offset in Stage 8, which is smaller by \qty{20.6}{\percent}. The third most different parameter is the solenoid tilt in Stage 8, which is greater by \qty{8.33}{\percent}.

\begin{table*}[t]
\caption{\label{tab:solution_params} Parameters for Solutions 1 and 2.}
\scriptsize
\renewcommand{\arraystretch}{1.3}

\begin{subtable}{\textwidth}
\caption{\label{tab:example1_params} Solution 1.}
\begin{ruledtabular}
\begin{tabular}{lcccccccc}
& \multicolumn{8}{c}{Value} \\
\cline{2-9}
Decision variable & Stage 1 & Stage 2 & Stage 3 & Stage 4 & Stage 5 & Stage 6 & Stage 7 & Stage 8 \\
\hline
Half of absorber angle (\unit{\degree}) & 62.83 & 62.01 & 58.41 & 60.04 & 29.21 & 42.51 & 45.68 & 56.45 \\
Absorber offset (\unit{\milli\metre}) & 88.33 & 81.87 & 75.98 & 55.21 & 31.00 & 21.67 & 19.29 & 9.27 \\
Solenoid tilt (\unit{\degree}) & 0.93 & 1.30 & 1.15 & 1.06 & 0.67 & 0.87 & 0.79 & 0.62 \\
Solenoid current density (\unit{\ampere\per\square\milli\metre}) & 70.16 & 89.62 & 122.07 & 93.75 & 167.78 & 184.27 & 199.58 & 221.96 \\
RF cavity phase (\unit{\degree}) & 41.10 & 40.75 & 41.57 & 48.44 & 49.70 & 53.26 & 45.47 & 46.90 \\
RF cavity max gradient (\unit{\mega\volt\per\metre}) & 18.85 & 19.62 & 21.05 & 22.71 & 26.90 & 28.73 & 25.88 & 28.02 \\
Number of cells & 11 & 17 & 30 & 23 & 49 & 47 & 47 & 54 \\
\end{tabular}
\end{ruledtabular}
\end{subtable}

\vspace{1em}

\begin{subtable}{\textwidth}
\caption{\label{tab:example2_params} Solution 2.}
\begin{ruledtabular}
\begin{tabular}{lcccccccc}
& \multicolumn{8}{c}{Value} \\
\cline{2-9}
Decision variable & Stage 1 & Stage 2 & Stage 3 & Stage 4 & Stage 5 & Stage 6 & Stage 7 & Stage 8 \\
\hline
Half of absorber angle (\unit{\degree}) & 60.28 & 62.02 & 56.88 & 60.04 & 30.36 & 43.15 & 45.63 & 57.74 \\
Absorber offset (\unit{\milli\metre}) & 92.20 & 81.27 & 76.01 & 55.21 & 31.48 & 21.68 & 19.35 & 8.73 \\
Solenoid tilt (\unit{\degree}) & 0.93 & 1.30 & 1.15 & 1.08 & 0.67 & 0.86 & 0.83 & 0.65 \\
Solenoid current density (\unit{\ampere\per\square\milli\metre}) & 70.16 & 89.65 & 122.07 & 93.76 & 167.90 & 184.14 & 199.54 & 222.17 \\
RF cavity phase (\unit{\degree}) & 40.86 & 40.75 & 40.32 & 48.71 & 49.64 & 50.25 & 46.61 & 46.94 \\
RF cavity max gradient (\unit{\mega\volt\per\metre}) & 18.85 & 19.64 & 21.05 & 22.71 & 26.74 & 28.73 & 25.88 & 28.02 \\
Number of cells & 15 & 19 & 37 & 37 & 66 & 66 & 49 & 61 \\
\end{tabular}
\end{ruledtabular}
\end{subtable}

\end{table*}

\subsection{Ablation Studies}
\label{sec:ablation}

To further study the effects of each optimized system parameter on the improvement of the final beam metrics, we perform ablation studies on Solutions 1 and 2. For each parameter type listed in Table~\ref{tab:solution_params} as a decision variable, we reset the parameter values of that type across all stages to the baseline values in Table~\ref{tab:baseline_params}. 

We highlight a few results of these ablation tests presented in Tables~\ref{tab:sol1_ablation} and \ref{tab:sol2_ablation}. For both solutions, we note that the parameter type with the greatest effect on the final beam metrics is the absorber offset, which, when reset to the baseline, causes the final longitudinal emittance to increase significantly. Additionally, in the ablation tests on Solution 1, we observe that the final 6D emittance decreases significantly by \qty{14.3}{\percent} when the number of cells is ablated. For Solution 2, we also note that ablating the solenoid tilt increases the longitudinal emittance by \qty{10.2}{\percent}.

These results fall within our expectations. Firstly, the absorber offset and solenoid tilts set the values of $w$ and $D$ respectively in $g_L$ and $g_T$ in Eqs.~\ref{eq:trans_cool} and \ref{eq:long_cool}. Consequently, changing the offsets and tilts should exchange the net amount of 2D longitudinal and transverse cooling. Our ablation tests for absorber offset reflect this behavior. For both solutions, once the offsets were reset to the baseline, the final longitudinal emittance increased significantly while the transverse emittance decreased. However, as we mentioned earlier, the transverse emittance does not decrease in an exactly compensating way such that the net 6D cooling is invariant. Again, we will explain this behavior in Sec.~\ref{sec:equilibrium_emittance} through the perspective of the equilibrium emittances of each stage, which mark the lowest achievable emittances. On the other hand, we note that the increase in 6D emittance when the solenoid tilts and absorber offsets are reset may also partly be attributed to non-optimal wedge-shaped absorber slopes/angles. For a given amount of dispersion added to the beam by the tilted solenoids and a given set of absorber offsets, there should be a corresponding set of absorber angles that makes the dispersed beam as uniform in energy as possible (lowering the longitudinal emittance) by allowing different parts of the beam to pass through different ideal amounts of absorber material.

The effect of resetting the number of cells on the final emittance is also expected. A larger number of cells in each stage would lead to a greater net amount of cooling performed and consequently lower final emittances in both the transverse and longitudinal planes. However, there are diminishing returns to adding more cooling cells to each stage as the emittance approaches the equilibrium value, which is why the emittance does not decrease proportionally to the increase in system length/numbers of cells. 

The above results have helped identify and confirm the individual parameter types most influential within each optimized configuration. However, interpreting their effects in greater detail requires considering both the achievable emittances within a stage and how closely the beam approaches them, given finite channel lengths. We therefore examine these equilibrium limits in the following section to further characterize the origins of the observed improvements in cooling performance and system length.

\begin{table*}[t]
\caption{\label{tab:ablation_performance} Ablation study results for Solutions 1 and 2 using 100k particles. The rows for each ablated variable give percentage changes relative to the unablated case presented in the first row. For a given ablated variable, the value used for every stage is reset to the baseline configuration value used in Ref.~\cite{stratakis2015rectilinear_cooling} and listed in Table~\ref{tab:baseline_params}.}
\scriptsize
\renewcommand{\arraystretch}{1.3}

\begin{subtable}{\textwidth}
\caption{\label{tab:sol1_ablation} Solution 1.}
\begin{ruledtabular}
\begin{tabular}{lcccc}
& \multicolumn{4}{c}{Performance metric} \\
\cline{2-5}
Ablated variable & Transmission & Transverse emittance & Longitudinal emittance & 6D emittance \\
\hline
None & \qty{33.06}{\percent} & \qty{0.306}{\milli\metre} & \qty{1.660}{\milli\metre} & \qty{0.155}{\cubic\milli\metre} \\
Absorber angle & \qty{-3.95}{\percent} & \qty{+0.87}{\percent} & \qty{+1.55}{\percent} & \qty{+3.33}{\percent} \\
Absorber offset & \qty{+0.33}{\percent} & \qty{-3.52}{\percent} & \qty{+15.55}{\percent} & \qty{+7.55}{\percent} \\
Solenoid tilt & \qty{+1.01}{\percent} & \qty{-1.57}{\percent} & \qty{+5.69}{\percent} & \qty{+2.39}{\percent} \\
Solenoid current density & \qty{+2.85}{\percent} & \qty{+2.87}{\percent} & \qty{+3.43}{\percent} & \qty{+9.46}{\percent} \\
RF cavity phase & \qty{-1.64}{\percent} & \qty{-0.43}{\percent} & \qty{-0.39}{\percent} & \qty{-1.24}{\percent} \\
RF cavity max gradient & \qty{-0.27}{\percent} & \qty{+0.61}{\percent} & \qty{+0.39}{\percent} & \qty{+1.62}{\percent} \\
Number of cells & \qty{+5.53}{\percent} & \qty{-4.21}{\percent} & \qty{-6.60}{\percent} & \qty{-14.30}{\percent} \\
\end{tabular}
\end{ruledtabular}
\end{subtable}

\vspace{1em}

\begin{subtable}{\textwidth}
\caption{\label{tab:sol2_ablation} Solution 2.}
\begin{ruledtabular}
\begin{tabular}{lcccc}
& \multicolumn{4}{c}{Performance metric} \\
\cline{2-5}
Ablated variable & Transmission & Transverse emittance & Longitudinal emittance & 6D emittance \\
\hline
None & \qty{33.76}{\percent} & \qty{0.300}{\milli\metre} & \qty{1.484}{\milli\metre} & \qty{0.134}{\cubic\milli\metre} \\
Absorber angle & \qty{-1.18}{\percent} & \qty{+0.20}{\percent} & \qty{+0.06}{\percent} & \qty{+0.46}{\percent} \\
Absorber offset & \qty{-0.23}{\percent} & \qty{-3.68}{\percent} & \qty{+20.30}{\percent} & \qty{+11.60}{\percent} \\
Solenoid tilt & \qty{+0.63}{\percent} & \qty{-3.59}{\percent} & \qty{+10.17}{\percent} & \qty{+2.39}{\percent} \\
Solenoid current density & \qty{+3.51}{\percent} & \qty{+4.19}{\percent} & \qty{+2.39}{\percent} & \qty{+11.15}{\percent} \\
RF cavity phase & \qty{-1.22}{\percent} & \qty{+0.14}{\percent} & \qty{+0.01}{\percent} & \qty{+0.30}{\percent} \\
RF cavity max gradient & \qty{-0.27}{\percent} & \qty{+0.67}{\percent} & \qty{-0.53}{\percent} & \qty{+0.81}{\percent} \\
Number of cells & \qty{+1.02}{\percent} & \qty{-1.05}{\percent} & \qty{-2.85}{\percent} & \qty{-4.88}{\percent} \\
\end{tabular}
\end{ruledtabular}
\end{subtable}

\end{table*}

\subsection{Equilibrium Emittances}
\label{sec:equilibrium_emittance}

The normalized RMS emittances reach their equilibrium values when the cooling and heating terms in the equations describing the change in transverse and longitudinal emittance through the cooling channel (Eqs.~\ref{eq:trans_cool} and \ref{eq:long_cool}) are equal. Thus, setting Eqs.~\ref{eq:trans_cool} and \ref{eq:long_cool} to zero, we obtain the following expressions in Ref.~\cite{stratakis2015rectilinear_cooling} for the transverse and longitudinal equilibrium emittances: 
\begin{equation} \label{eq:trans_equilib}
    \epsilon^{\text{eq}}_T=\left( \dfrac{dE}{ds}\right)^{-1} \dfrac{\beta_T E_s^2}{2\beta g_T m_\mu c^2 L_R}
\end{equation}
and
\begin{equation} \label{eq:long_equilib}
    \epsilon^{\text{eq}}_L=\left( \dfrac{dE}{ds}\right)^{-1} \dfrac{\beta^2 E \beta_L}{2g_L} \dfrac{d\langle \Delta E^2 \rangle}{ds},
\end{equation}
where $E$ is the beam energy, $dE/ds$ is the rate of energy loss through the system determined using the Bethe-Bloch equation \cite{Caso1998BetheBlochEq}, $d\langle \Delta E^2 \rangle/ds$ determines the amount of energy straggling as calculated in Ref.~\cite{Fano1963Penetration}, $\beta_T$ is the transverse beta function, $\beta_L$ is the longitudinal beta function defined in Ref.~\cite{Neuffer2001Longitudinalbeta}, $E_s\approx\qty{13.6}{\mega\electronvolt}$ is the characteristic scattering energy, and $L_R$ is the radiation length of the absorber material (${\sim}\qty{8.904}{\metre}$ for liquid hydrogen and ${\sim}\qty{1.149}{\metre}$ for lithium hydride, matching the values used in the original ICOOL simulation \cite{stratakis2015rectilinear_cooling, Agostinelli2003Geant4, Navas2024PDG}). We found the dispersion and transverse beta function of the beam when it arrives at the locations of the absorbers of each stage by re-simulating the system without the absorbers and RF cavities and then averaging the values of the metrics across the latter half of each stage. For further details of the formulae and approximations used in the variables of Eqs.~\ref{eq:trans_equilib} and \ref{eq:long_equilib}, see Ref.~\cite{stratakis2015rectilinear_cooling} and the related sources cited.

Using the equations above to approximate the equilibrium emittances, we find the percentage changes relative to the baseline system in the transverse and longitudinal equilibrium emittances of each stage of Solutions 1 and 2. As shown in Table~\ref{tab:equilib_emittance_changes}, we observe that the most significant changes are in the 6th and 8th stages for both solutions, where the longitudinal equilibrium emittance is lower by up to \qty{46.5}{\percent}, the transverse equilibrium emittance is higher by up to \qty{13.4}{\percent}, and the 6D equilibrium emittance is lower by up to \qty{32.2}{\percent}. 

Observing Eqs.~\ref{eq:trans_equilib} and \ref{eq:long_equilib}, it is apparent that the dispersion $D$ and relative absorber offset $w$ within $g_T$ and $g_L$ do not exchange the equilibrium emittances in a way that preserves the 6D equilibrium emittance. Thus, this explains why it is possible to sacrifice some of the transverse equilibrium emittance for a disproportionately greater improvement in longitudinal equilibrium emittance and ultimately a lower 6D equilibrium emittance.

Returning to our earlier observation that the Stage 6 solenoid tilt and Stage 8 absorber offset differed the most from the baseline in both Solutions 1 and 2, it now seems that these changes likely improved the cooling performance, at least in part, by increasing the average cooling rate in the process of lowering the 6D equilibrium emittance. Indeed, in addition to the 6D equilibrium emittance decreasing the most in Stages 6 and 8, we also find that the effective dispersion $D/w$ within $g_T$ and $g_L$ changes the most (between \qty{23.0}{\percent} and \qty{34.5}{\percent}) in these two stages compared to the baseline. On the other hand, the transverse and longitudinal beta functions across all stages of both solutions are within \qty{3}{\percent} (with the majority within \qty{1}{\percent}) of the baseline, which is expected given that the solenoid currents and RF cavity voltages were conservatively upper bounded to be within \qty{1}{\percent} higher than the baseline values for engineering feasibility. Thus, with all other variables also changing negligibly in Eqs.~\ref{eq:trans_equilib} and \ref{eq:long_equilib}, the solenoid tilts and absorber offsets, which control $D$ and $w$ respectively, indeed have the greatest effect on the equilibrium emittances in these two solutions.

While the above discussion helps explain the performance improvements in the last three stages of the cooling channel, where the emittances approach closer to their equilibrium values, other factors may contribute more dominantly to the improvements in some of the earlier stages. In Stage 5, for example, there is a significant improvement in the average 6D cooling rate despite little change in the 6D equilibrium emittance.

\begin{table*}[t]
\caption{\label{tab:equilib_emittance_changes}
Percent changes in the longitudinal, transverse, and 6D equilibrium emittances of Solutions 1 and 2 relative to those of the baseline system.}
\begin{ruledtabular}
\scriptsize
\renewcommand{\arraystretch}{1.3}
\begin{tabular}{ccccccc}
& \multicolumn{3}{c}{Solution 1}
& \multicolumn{3}{c}{Solution 2} \\
\cline{2-4}\cline{5-7}
Stage number
& Longitudinal
& Transverse
& 6D
& Longitudinal
& Transverse
& 6D \\
\hline
1 & \qty{-4.17}{\percent}  & \qty{+0.10}{\percent} & \qty{-3.97}{\percent}  & \qty{-2.59}{\percent}  & \qty{-0.04}{\percent}  & \qty{-2.67}{\percent}  \\
2 & \qty{+6.66}{\percent}  & \qty{-1.03}{\percent} & \qty{+4.47}{\percent}  & \qty{-7.30}{\percent}  & \qty{+1.61}{\percent}  & \qty{-4.29}{\percent}  \\
3 & \qty{-5.85}{\percent}  & \qty{+0.26}{\percent} & \qty{-5.35}{\percent}  & \qty{-5.72}{\percent}  & \qty{+0.66}{\percent}  & \qty{-4.48}{\percent}  \\
4 & \qty{-0.69}{\percent}  & \qty{-0.27}{\percent} & \qty{-1.23}{\percent}  & \qty{-3.88}{\percent}  & \qty{+0.43}{\percent}  & \qty{-3.06}{\percent}  \\
5 & \qty{-2.62}{\percent}  & \qty{+0.11}{\percent} & \qty{-2.40}{\percent}  & \qty{+6.57}{\percent}  & \qty{-0.47}{\percent}  & \qty{+5.58}{\percent}  \\
6 & \qty{-42.28}{\percent} & \qty{+8.35}{\percent} & \qty{-32.24}{\percent} & \qty{-39.31}{\percent} & \qty{+7.52}{\percent}  & \qty{-29.85}{\percent} \\
7 & \qty{-9.19}{\percent}  & \qty{+1.63}{\percent} & \qty{-6.20}{\percent}  & \qty{-18.45}{\percent} & \qty{+3.03}{\percent}  & \qty{-13.43}{\percent} \\
8 & \qty{-36.64}{\percent} & \qty{+8.52}{\percent} & \qty{-25.38}{\percent} & \qty{-46.45}{\percent} & \qty{+13.43}{\percent} & \qty{-31.10}{\percent} \\
\end{tabular}
\end{ruledtabular}
\end{table*}

\section{Conclusion}

We have shown that, using a genetic algorithm coupled with full-physics simulations to perform multiobjective optimizations, we are able to find significant ways to improve the performance of a 6D ionization cooling channel. For two pairs of competing objectives, final transverse and final longitudinal emittance, and 6D emittance and total system length, we found sets of solutions that demonstrated predictable tradeoffs between the objectives while also significantly dominating the baseline solution with parameters specified in Ref.~\cite{stratakis2015rectilinear_cooling}. Furthermore, by using ablation studies while considering the equilibrium emittances, we effectively gained insights into the system parameters that most significantly affected the objectives or contributed to the improvements.

From the optimization of longitudinal and transverse emittances, we found solutions that can separately lower the final emittances down to \qty{1.17}{\milli\metre} in the longitudinal plane and \qty{0.29}{\milli\metre} in the transverse plane. Consistent with theory, we also found that the ratio between dispersion and the position of the beam relative to the tip of the absorber changes most significantly along the Pareto front as solutions trade cooling in one plane for the other. To date, while emittance exchange involving wedge-shaped absorbers has previously been demonstrated experimentally, this work is unique in that it uses a genetic algorithm to discover the theorized tradeoff through particle tracking simulations \cite{Maradia2023MomentumCooling, MICE2020EmittanceExchange}. 

From the optimization of 6D emittance and system length, compared to the baseline in Ref.~\cite{stratakis2015rectilinear_cooling}, we found solutions that can shorten the cooling channel by up to \qty{39.1}{\percent} while maintaining a similar 6D emittance, as well as solutions that can lower the 6D emittance by up to \qty{23.6}{\percent} at the cost of some length, all while maintaining a similar beam transmission of approximately \qty{33}{\percent}. Through ablation studies on two representative solutions at these two extremes, we found that the number of cooling cells and the parameters controlling emittance exchange, particularly the solenoid tilts and absorber offsets, had some of the largest effects on the performance. These results suggest that when optimizing the cooling channel for efficiency, it is important to simultaneously consider how cooling is distributed between stages as well as how it is distributed between the transverse and longitudinal planes. Specifically, the beam’s closer approach to the equilibrium emittances in the later stages of the baseline system suggests that additional cells in these stages yield marginal cooling gains, allowing substantial reductions in length with only modest losses in net cooling. Furthermore, given that the equilibrium 6D emittance is not invariant under changes to the effective dispersion $D/w$, we found that it is preferable to significantly bias the system towards cooling in the longitudinal plane, especially in the last three stages, to lower the equilibrium 6D emittances and consequently the final 6D emittance of the beam. 

At the same time, the exceptionally large improvement in the relative 6D cooling rate in Stage 5 in the absence of significantly lower transverse and longitudinal equilibrium emittances shows that equilibrium emittance alone cannot fully account for the optimized performance. We conjecture that correlations among parameters and the state of the beam delivered from one stage to the next, characterized, for example, by its matching and dispersion, are also important. Given that the optimizer is allowed to simultaneously vary all the tunable parameters across all eight cooling stages, it is very possible that these significant improvements are due to coordinated changes across stages that would be hard to reveal through ablation studies or by varying individual parameters independently. This motivates further studies into the interactions between the cooling stages across the channel and the overall structure of the cooling channel itself. 

Future work should also explore larger-parameter-space multiobjective optimizations that include the section of the cooling system before bunch merging and the section of final cooling, optimizations that include space charge in the simulations (see Appendix~\ref{sec:space_charge} for a brief analysis), and optimizations of newer iterations of the system design with realistic solenoid and RF errors added, similar to the work in Ref.~\cite{zhu2025rectilinear}. Additionally, for these optimizations of the system with significantly more parameters and possibly more than two objectives, it would be worthwhile to explore the use of surrogate models that could substantially reduce the computational cost.

These future considerations are particularly timely as the muon collider program moves toward demonstrating 6D ionization cooling experimentally. This work has shown how multiobjective optimization can serve as an effective tool to improve the performance of a muon cooling channel, while also being a means of identifying the underlying physical mechanisms and design tradeoffs of an otherwise highly complex system. Consequently, these genetic algorithm-based optimization techniques will likely also be most immediately applicable in efforts towards a viable 6D ionization cooling demonstrator of a similar design to the one studied in this work. In the past, the Muon Ionization Cooling Experiment (MICE) has successfully demonstrated 4D transverse ionization cooling with a system that features a single absorber and no reacceleration of the particles \cite{MICE2020Cooling, MICE2024Transverse}. However, the International Muon Collider Collaboration (IMCC) is now pushing for a 6D muon cooling demonstrator, which is envisioned to feature many absorbers and cooling cells, as well as RF cavities and magnets \cite{2026esppu_muon_collider_backup, accettura2023towards_muon_collider, Rogers2023Demonstrator}. The results in this work, along with future multiobjective optimizations specific to the parameter ranges and designs of the demonstrator program, have the potential to significantly inform the final design of a cooling channel that balances physical, engineering, and logistical considerations to achieve the best possible performance for a future muon collider. 

\section*{Acknowledgments}

A.Z. and C.P. would like to thank Diktys Stratakis for generously providing the detailed specifications of his cooling channel design proposed in Ref.~\cite{stratakis2015rectilinear_cooling} and for offering valuable insights and feedback for this work. This work was completed in part with resources provided by the University of Chicago’s Research Computing Center.

\section*{Data Availability}
The data are available upon reasonable request from the authors.

\appendix

\section{Space Charge Effects}
\label{sec:space_charge}
Given that our simulations do not include space charge forces, we estimate the size of their effect on the approximately axisymmetric beam at the end of the cooling channel by comparing the space charge and emittance terms in envelope equations of the beam.

To obtain approximations for the relative sizes of these two terms, we use the following known transverse and longitudinal envelope equations for an RMS-equivalent uniform ellipsoidal beam bunch \cite{reiser1994theory}:
\begin{equation}
    \sigma_T''+k_{T0}^2\sigma_T-\dfrac{K_T}{5\sigma_T}-\dfrac{\epsilon_{xx',\text{RMS}}^2}{\sigma_T^3}=0
\end{equation}
and
\begin{equation}
    \sigma_z''+k_{z0}^2\sigma_z-\dfrac{K_L}{5\sqrt{5}\sigma_z^2}-\dfrac{\epsilon_{zz',\text{RMS}}^2}{\sigma_z^3}=0,
\end{equation}
where $\sigma_z$ and $\sigma_T$ are the longitudinal and transverse standard deviations in the particle position distributions, $k_{T0}$ and $k_{z0}$ are the focusing constants, and $\epsilon_{xx',\text{RMS}}$ and $\epsilon_{zz',\text{RMS}}$ are the geometric RMS emittances. $K_T$ and $K_L$ are the generalized perveances that describe the space charge effect, which are expressed as \cite{reiser1994theory}
\begin{equation}
    K_T=\dfrac{3}{2}\dfrac{Nr_c}{\beta_0^2\gamma_0^2}\dfrac{1}{\sqrt{5}\sigma_z}\left(1 -\dfrac{g}{2}\dfrac{\sigma_T^2}{\gamma_0^2 \sigma_z^2}\right)
\end{equation}
and
\begin{equation}
    K_L=\dfrac{3}{2}\dfrac{gNr_c}{\beta_0^2\gamma_0^5},
\end{equation}
where $\beta_0=v_0/c$ is the normalized velocity of the centroid of the beam, $\gamma_0=1/\sqrt{1-\beta_0^2}$, $N\approx\num{5.9e12}$ is a realistic approximate number of particles at the end of the cooling channel \cite{stratakis2015rectilinear_cooling}, $r_c=\qty{1.36e-17}{\metre}$ is the classical particle radius of a muon, and $g$ is the geometry factor. $g\ge 0$ is a function of $b/a$, the ratio between the beam pipe radius (\qty{45}{\milli\metre} in the last stage of our simulation) and the beam radius ($a={\sqrt{5}\sigma_T}$), and $\gamma_0Z/a$, the ratio between the rest-frame beam bunch half-length ($\gamma_0Z=\sqrt{5}\gamma_0\sigma_z$) and the beam radius \cite{reiser1994theory, Allen1994ImageEffects}. $g$ is generally non-analytical, but has a maximum value of approximately $0.67+2\ln{(b/a)}$ in the long-bunch limit, where $\gamma_0Z/a\gg1$ \cite{reiser1994theory, Allen1994ImageEffects}. Given that our final $\gamma_0Z/a$ is around 15, we choose to approximate $g$ with this expression.

For the optimization of 6D emittance and system length, we find that the ratio of the emittance term to the space charge term in the longitudinal plane, $5\sqrt{5}\epsilon_{zz',\text{RMS}}^2/(K_L\sigma_z)$, is approximately 1.9 for Solution 1 and 1.5 for Solution 2. This suggests that longitudinal space charge effects are potentially non-negligible and warrant future investigation. On the other hand, the ratio of the terms in the transverse plane, $5\epsilon_{xx',\text{RMS}}^2/(K_T\sigma_T)$, is approximately 79 for Solution 1 and 67 for Solution 2. Thus, the effects on the beam of the transverse emittance term are significantly greater than those of the transverse space charge term.   

Generally, for the beam energies achieved at the end of our cooling channel and a bunch charge of \num{5.9e12} muons, we find that the longitudinal space charge term becomes comparable to the emittance term (the ratio is approximately 1) when the normalized longitudinal emittance reaches around \qty{1.45}{\milli\metre}. This is consistent with previous simulation studies that have shown that significant particle loss and resistance to cooling due to space charge forces occur when the longitudinal emittance is smaller than \qty{1.50}{\milli\metre} \cite{Stratakis2013SpaceCharge}. In the transverse plane, an emittance of approximately \qty{0.043}{\milli\metre} would be needed for the space charge and emittance terms to be comparable. This is an order of magnitude below what has been achievable using this cooling channel, so transverse space charge effects are small in general.

\bibliography{references}

\end{document}